\documentclass[
    aps,
    prl,
    reprint,
    superscriptaddress,
    longbibliography
]{revtex4-2}

\usepackage{graphicx}
\usepackage{amsmath}
\usepackage{amssymb}
\usepackage{bm}
\usepackage{braket}
\usepackage{booktabs}
\usepackage{tabularx}
\usepackage{xcolor}

\usepackage[
    colorlinks=true,
    linkcolor=red,
    citecolor=blue,
    urlcolor=blue
]{hyperref}

\newcommand{\hc}{\mathrm{H.c.}}
\newcommand{\tr}{\operatorname{Tr}}

\newcommand{\EMappendix}[1]{%
	\par\refstepcounter{section}%
	\noindent\textit{Appendix~\thesection: #1.}---\ignorespaces
}

\begin{document}
\title{Spontaneous Loop-Current-Order-Induced Massive Dirac Magnetism and Chiral Topological Superconductivity}

\author{Jianqi Zhong}
\affiliation{Thrust of Advanced Materials \& Quantum Science and Technology Center, The Hong Kong University of Science and Technology (Guangzhou), 1 Duxue Rd., Nansha, Guangzhou, China}

\author{Xiaoxu Wang}
\affiliation{Wuhan National High Magnetic Field Center \& School of Physics, Huazhong University of Science and Technology, Wuhan, China}

\author{Lu-Yao Zhong}
\affiliation{Department of Physics, Hong Kong University of Science and Technology, Clear Water Bay, Hong Kong, China}

\author{Xun-Jiang Luo}
\affiliation{Anhui Province Key Laboratory of Low-Energy Quantum Materials and Devices,
High Magnetic Field Laboratory, HFIPS, Chinese Academy of Sciences, Hefei, Anhui 230031, China}

\author{Jinyu Zou}
\affiliation{Wuhan National High Magnetic Field Center \& School of Physics, Huazhong University of Science and Technology, Wuhan, China}

\author{Benjamin T. Zhou}
\email{tongz@hkust-gz.edu.cn}
\affiliation{Thrust of Advanced Materials \& Quantum Science and Technology Center, The Hong Kong University of Science and Technology (Guangzhou), 1 Duxue Rd., Nansha, Guangzhou, China}

\begin{abstract}
A massive Dirac fermion in space dimension of two provides both a prototype for nontrivial band geometry and a precursor of chiral topological superconductivity (TSC). Motivated by the latest advances in unconventional magnetism, here we propose the concept of massive Dirac magnetism (MDM): an unconventional form of hybrid-parity magnetism which hosts by itself a massive Dirac fermion without any spin-orbit coupling. We propose a minimal model realization of the MDM state on a $P\mathcal{T}$-symmetric coplanar anti-ferromagnet on a square-octagon lattice, where the emergence of spontaneous loop-current order (SLCO) under repulsive electron-electron interactions combines with the parent coplanar exchange fields to produce the characteristic helical spin textures of a massive Dirac fermion. We further predict that the MDM state is compatible with conventional superconductivity, and the introduction of $s$-wave pairing in MDM directly materializes a fully gapped chiral topological superconductor. Our findings establish an unconventional form of hybrid-parity magnetism that serves as an ideal platform for quantum geometric effects and chiral TSC.
\end{abstract}

\maketitle
\setlength{\parskip}{0pt plus 1pt minus 0.25pt}
\textbf{}
\textcolor{blue}{\emph{Introduction.}}--- Recent developments in unconventional magnetism have substantially expanded the landscape of non-relativistic spin splitting, ranging from even-parity altermagnetism to odd- and hybrid-parity magnetism~\cite{vsmejkal2022beyond, vsmejkal2022emerging, vsmejkal2020crystal, wu2007fermi, bai2024altermagnetism, feng2022anomalous, gonzalez2021efficient, wong2026engineering, vsmejkal2022giant, karube2022observation, hu2025catalog, luo2026spin, zeng2026odd, hellenes2023p, brekke2024minimal, chakraborty2025highly, luo2026unconventional, guo2026hybrid, liu2026nonrelativistic, neumann2026odd, kitagawa2011transport,  zhong2026floquet, zhang2024predictable, kaushal2025altermagnetism, sun2024altermagnetism, duan2025antiferroelectric, gu2025ferroelectric, zhu2025two, belashchenko2025giant, peng2025ferroelastic,luo2026hidden}. While collinear magnets exhibit unidirectional spin polarization pinned along a single axis, latest discoveries of coplanar magnetism have demonstrated two-dimensional spin-momentum locking analogous to relativistic spin-orbit coupling (SOC)~\cite{liu2026nonrelativistic, luo2026unconventional}. This line of rapid advances naturally raises a fundamental question: does there exist a form of unconventional magnetism with spin-momentum locking described by an intrinsic massive Dirac fermion $H(\bm{k}) = \bm{k}\cdot\bm{\sigma} + m \sigma_z$? 

The quest of such an unconventional magnet - which we term a massive Dirac magnet (MDM) - is clearly desirable and rewarding, since the massive Dirac Hamiltonian underlies almost the entire spectrum of topological phases. In particular, as a massive Dirac fermion provides the precursor of effective spinless chiral $p$-wave pairing~\cite{kitaev2001unpaired, qi2010chiral, wang2015chiral, alicea2010majorana, zhang2008pxip, sau2010generic, thompson2020chiral, chung2011halfmetal, li2016shiba, fu2008superconducting, zhou2016ising, zhou2023non}, a MDM can serve as an ideal platform for chiral topological superconductivity (TSC) in the absence of any SOC or external magnetic fields, saving complications from field-induced depairing effects and weak SOC in existing proposals for chiral TSC~\cite{potter2011engineering, sau2012materials, weithofer2013chiral, loder2015route, heinsdorf2026proximitizing, smith2016chirality, liudeng2026topological, lesser2020flux, jian2021chiral, gorol2022signatures, doak2023singlet,  huang2019proximity}.

The challenge of materializing the MDM state can easily be disguised by the apparent simplicity of the massive Dirac model. In fact, for a non-relativistic magnet to host an intrinsic massive Dirac fermion, two stringent constraints must be met simultaneously: (i) involvement of all three orthogonal spin components (Pauli matrices), and (ii) hybridization among orthogonal odd-parity $p$-wave components and an even-parity $s$-wave component. In existing proposals for odd-parity magnetism, however, effective symmetries underlying the momentum-space spin textures usually forbid a Dirac mass term, leaving symmetry-protected spin degeneracies at high-symmetry momenta~\cite{lin2025odd, zhu2026floquet, huang2026light}. Previously proposed coplanar hybrid-parity magnets exhibit at most one odd-parity spin component, lacking the two mutually orthogonal odd-parity components required for the MDM~\cite{luo2026unconventional, guo2026hybrid}.

In this Letter, we propose spontaneous loop-current order (SLCO) as a route toward MDM and chiral TSC in a coplanar magnet. Unlike previous approaches relying on light-driving or prescribed loop-current patterns, the loop current order is established spontaneously under electron-electron interactions. The MDM state subsequently emerges from the interplay between coplanar exchange fields and SLCO, which gives rise to hybrid-parity spin splitting that produces precisely the characteristic spin texture of a massive Dirac fermion. We further predict that the MDM state generically coexists with $s$-wave superconducting pairing, which immediately turns the system into a fully gapped chiral TSC hosting chiral Majorana modes. Our findings establish MDM as a rare nodeless form of hybrid-parity magnetism, opening new avenues for explorations of quantum geometry, correlated phases and unconventional superconductivity.

\textcolor{blue}{\emph{General symmetry analysis for massive Dirac magnetism}---} To identify the symmetry criterion for MDM state under coplanar magnetic configurations, we first introduce the celebrated form of a Dirac fermion: $ H_{\rm MD}(\bm q)
 =\epsilon(\bm k)\sigma_0
 +v_1k_1\Gamma_1+v_2k_2\Gamma_2
 +m\Gamma_3$, where $\Gamma_a=\hat{\bm e}_a\cdot\bm\sigma$ are three spin Pauli matrices satisfying $\{\Gamma_a,\Gamma_b\}=2\delta_{ab}\sigma_0$. Here, two out of the three components are odd in momentum $\bm{k}$, whereas the remaining mass term must be parity-even. This unique parity structure is essential for creating a two-dimensional MDM.

\begin{figure}[t]
	\centering
	\includegraphics[width=0.48\textwidth]{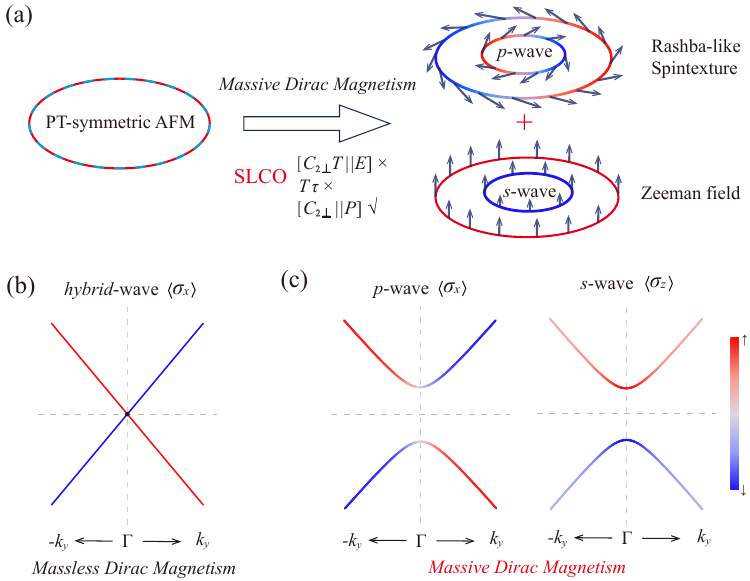}
\caption{The schematic of SLCO-induced MDM. (a) SLCO breaks $\mathcal A=[C_{2\perp}\mathcal T\Vert E]$ and $\mathcal S=\mathcal T\tau$ while preserving $\mathcal B=[C_{2\perp}\Vert\mathcal P]$. The resulting spin texture combines Rashba-like $p$-wave and Zeeman-like $s$-wave components. Tangential arrows show the in-plane spin texture, while vertical arrows indicate the common effective Zeeman field. (b) Schematic band dispersion of a nodal hybrid-parity magnet near $\Gamma$ point. Although an even-parity $\sigma_z$ component is present, its momentum-dependent form factor, e.g., $d_z(\bm k)\propto k_xk_y(k_x^2-k_y^2)$, vanishes along $k_x=0$ and $k_y=0$. Consequently, only the odd-parity spin polarization is visible, and the Dirac crossing at $\Gamma$ remains gapless. (c) MDM along the same momentum cut, exhibiting odd-parity $p$-wave $\langle\sigma_x\rangle$ and finite even-parity $s$-wave $\langle\sigma_z\rangle$ projections, which open a Dirac gap. }
	\label{fig1}
\end{figure}

To realize this parity structure, we consider a coplanar antiferromagnet in which inversion $\mathcal P$ exchanges sites with opposite moments, making the magnetic state $\mathcal{PT}$-symmetric [Fig.~\ref{fig1}(a)].
This motivates the unitary spin-space symmetry $\mathcal B=[C_{2\perp}\Vert\mathcal P]$ in the absence of SOC, with $C_{2\perp}$ denoting a $\pi$ spin rotation about the normal axis to the magnetic plane. Here, $[g_s\Vert g_l]$ denotes an operation with $g_s$ acting in spin space and $g_l$ in real space.
The parity of each spin component is further constrained by two additional anti-unitary symmetries: (i) the coplanar spin moments are invariant under $\mathcal A=[C_{2\perp}\mathcal T\Vert E]$, where $\mathcal T$ is time
reversal and $E$ is the identity operator in the lattice space; (ii) the translation $\tau$, which
exchanges sites with opposite spin moments, leads to another anti-unitary symmetry
$\mathcal S=\mathcal T\tau$.
These symmetries impose the following constraints on the spin polarizations $\bm{s}=(\bm{s}_{\parallel},s_z)$ of Bloch states:
\begin{equation}
\begin{aligned}
 \mathcal A:\quad \bm{s}(-\bm{k})
   &= \bigl(\bm{s}_{\parallel}(\bm{k}),-s_z(\bm{k})\bigr),\\
 \mathcal B:\quad \bm{s}(-\bm{k})
   &= \bigl(-\bm{s}_{\parallel}(\bm{k}),s_z(\bm{k})\bigr),\\
 \mathcal S:\quad \bm{s}(-\bm{k})
   &= \bigl(-\bm{s}_{\parallel}(\bm{k}),-s_z(\bm{k})\bigr).
\end{aligned}
\label{eq:spin_parity_constraints}
\end{equation}
Among these symmetries, $\mathcal B$ allows precisely the
desired parity structure with two odd-components and one even-component required by a massive Dirac magnet. Although
$\mathcal A$ is also compatible with hybrid-parity magnetism, its
allowed odd-parity term involves only one single spin component and thus cannot support MDM [Fig.~\ref{fig1} (b)]. Moreover, combining $\mathcal A$ and $\mathcal B$ recovers $\mathcal{PT}$,
which enforces Kramers degeneracy at every $\bm k$ and a massive Dirac fermion cannot emerge; combining $\mathcal B$
 with $\mathcal S$ forces $s_z(\bm{k})=0$ everywhere and eliminates the Dirac mass term;
$\mathcal B$ together with inversion
$\mathcal P$, on the other hand, forces $\bm{s}_{\parallel}(\bm{k}) = \bm{0}$ and eliminates the two odd-parity components that constitute the Dirac kinetic term.
The symmetry requirement for MDM state can be summarized as follows: 
$\mathcal B$ can be preserved, while $\mathcal A$, $\mathcal S$,
and inversion $\mathcal P$ must all be broken [Fig.~\ref{fig1} (c)]. 
For the coplanar exchange configuration, $\mathcal A$-symmetry is generally preserved, which forbids the emergence of MDM states.





\begin{figure}[t]
	\centering
	\includegraphics[width=0.48\textwidth]{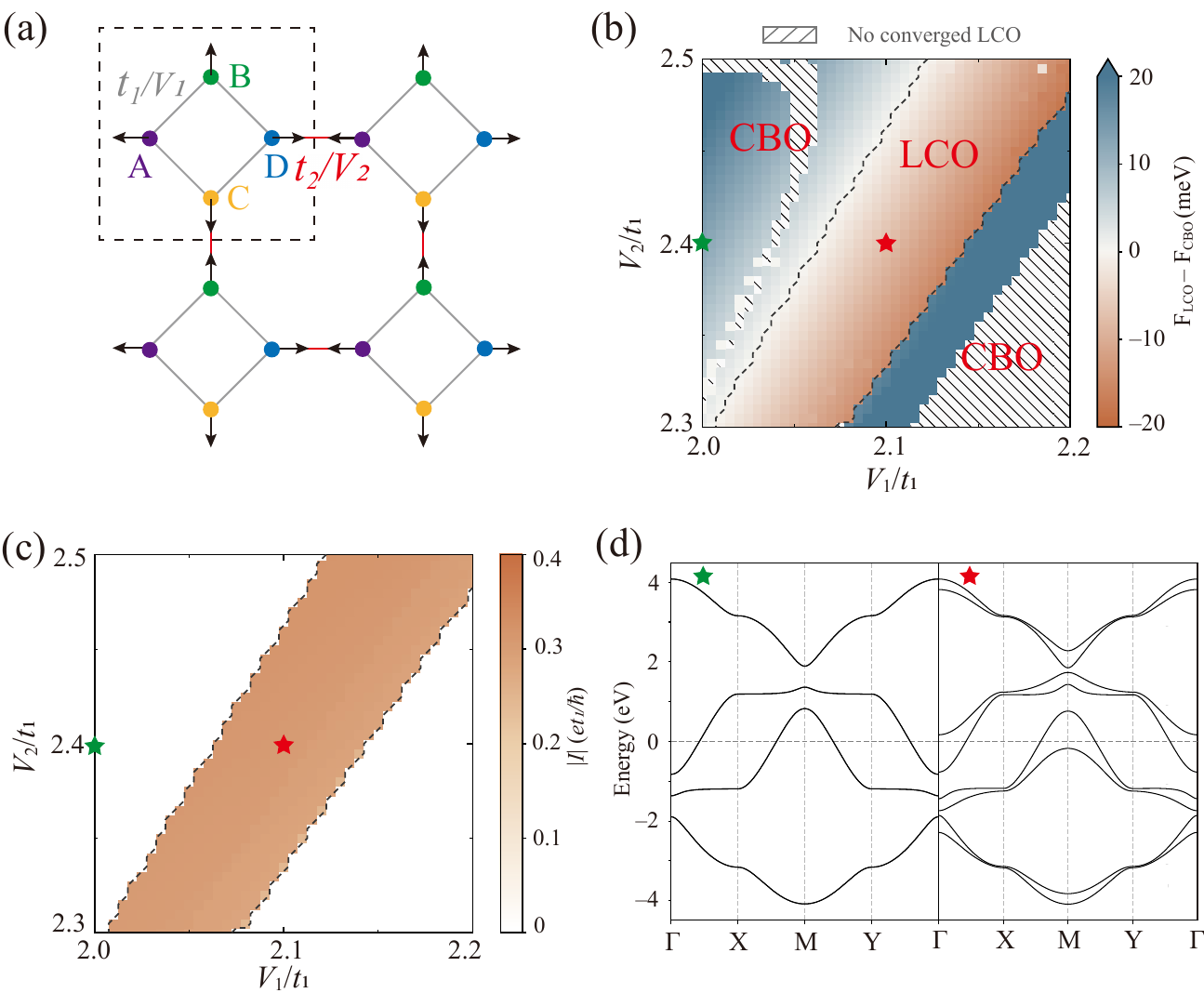}
\caption{Spontaneous loop-current order in the spiral magnet of square--octagon lattice.
(a) The dashed box encloses the four-site primitive cell. Black arrows
indicate the coplanar exchange fields, and $t_1$ and $t_2$ denote the
intracell and intercell hoppings, respectively.
(b) Self-consistent Hartree--Fock (HF) phase diagram at $M/t_1=0.4$,
$t_2/t_1=0.5$, filling $\nu=4$ electrons per cell with zero bare flux. The charge-bond-order (CBO) and LCO parameters on the bond $b$ are
$\Delta_b^{\rm CBO}=2\operatorname{Re}(\operatorname{Tr}_\sigma Q_b)$
and $\Delta_b^{\rm LCO}=2\operatorname{Im}(\operatorname{Tr}_\sigma Q_b)$,
where $Q_b$ is the spin-resolved bond density matrix. The color scale gives
the free-energy difference per cell, $F_{\rm LCO}-F_{\rm CBO}$, where
$F_{\rm CBO}$ denotes the no-charge current reference. 
(c) Magnitude of the spontaneous charge current $|I_b|$ induced by LCO state.
(d) HF band structures for the green star on the left and the LCO
state for red star on the right.}
	\label{fig2}
\end{figure}

\textcolor{blue}{\emph{Spontaneous loop-current order in the minimal model.}---}
Next, we investigate whether interactions can spontaneously break the anti-unitary $\mathcal A$-symmetry and generate LCO in a coplanar magnetic background. 
For concreteness, we consider a minimal extended Hubbard model with real electron hopping and nearest-neighbor density-density repulsions on a square-octagon lattice as shown in Fig.\ref{fig2}(a):
\begin{equation} \label{Eq2}
\begin{aligned}
        \hat H 
&=\sum_{b=1}^{2} \sum_{\braket{i,j}}t_b c^\dagger_{i}
c_{j}+\sum_{i}c^\dagger_{i}
(\bm M_i\cdot\bm\sigma)c_{i}+\sum_{b=1}^{2}\sum_{\braket{i,j},\sigma,\sigma'} V_b n_{i\sigma}
n_{j\sigma'},
\end{aligned}
\end{equation}
where $c_i=(c_{i\uparrow},c_{i\downarrow})^T$ is the usual two-component spinor, with $c_{i\sigma}^{\dagger}$ creating an electron with spin $\sigma$ at site $i$, and $n_{i\sigma}=c_{i\sigma}^{\dagger}c_{i\sigma}$. The index $b$ labels the two types of nearest-neighbor bonds. The intracell hopping $t_1$ and interacting $V_1$ connect sites around each square plaquette, whereas the intercell hopping $t_2$ and $V_2$ connect neighboring square plaquettes. The exchange fields $\bm M_i=M\bm n_i$ are defined by $(\bm n_A,\bm n_B,\bm n_C,\bm n_D)=(-\hat{\bm x},\hat{\bm y},-\hat{\bm y},\hat{\bm x})$ as shown in Fig~\ref{fig2} (a). 
The relevant symmetry in Eq.~\ref{Eq2} is the two-dimensional counterpart of $\mathcal B'=[C_{2\perp}\Vert C_{2z}]$. The lattice rotation exchanges sites with opposite moments ($A\leftrightarrow D$, $B\leftrightarrow C$), and the spin rotation restores the exchange pattern. Note that $\mathcal S=\mathcal{T}\tau$ is absent in this model as no lattice translation $\tau$ reverses spin moments. Importantly, we note that the full interacting model described by Eq.\ref{Eq2} respects the $\mathcal{A}$-symmetry before any spontaneous symmetry breaking occurs.

To characterize bond orders in the self-consistent Hartree--Fock solutions, we introduce the spin-resolved bond density matrix
$(Q_b)_{\sigma\sigma'}=
\langle c^\dagger_{j_b,\sigma'}c_{i_b,\sigma}\rangle$
for each directed bond $b:i_b\to j_b$. Its spin trace defines two
distinct order parameters - the charge bond order $\Delta_b^{\rm CBO}=2\operatorname{Re}\!\left(\tr_\sigma Q_b\right)$ and loop-current order $\Delta_b^{\rm LCO}=2\operatorname{Im}\!\left(\tr_\sigma Q_b\right)$ (Sec. I of SM~\cite{SM}). 
The charge current along the directed bond $b:i_b\to j_b$ is given by
$I_b=-\frac{e t_b}{\hbar}\Delta_b^{\rm LCO}$.
To determine whether interactions stabilize LCO, we compare the
free energies per unit cell under self-consistent LCO and CBO solutions,
$F_{\rm LCO}$ and $F_{\rm CBO}$ (See the Sec. I of SM~\cite{SM}). The resulting phase diagram Fig.~\ref{fig2} (b) contains a finite region with $F_{\rm LCO}-F_{\rm CBO}<0$, where spontaneous charge circulation is
energetically favored over CBO (real-space configurations of CBO and LCO in SM~\cite{SM}). The currents in this region reach $|I_b|\sim0.3\,e t_1/\hbar$ in the absence of
any external flux, as indicated by the values of $|I_b|$ in Fig.~\ref{fig2} (c). This spontaneous current circulation provides the exact symmetry breaking condition needed to lift the spin degeneracy of the coplanar magnet. In the CBO state, $\mathcal A$ and $\mathcal B'$ are both preserved, and their
product enforces Kramers degeneracy throughout the Brillouin zone (left oanel of Fig.~\ref{fig2} (d)). The on-set of LCO breaks $\mathcal A$ while retaining $\mathcal B'$, resulting in spin-split bands (right panel of Fig.~\ref{fig2} (d)). Thus, the emergence of spontaneous LCO lifts the spin degeneracies despite the $\mathcal{PT}$-symmetric coplanar magnetic background.


\begin{figure}[t]
	\centering
	\includegraphics[width=0.48\textwidth]{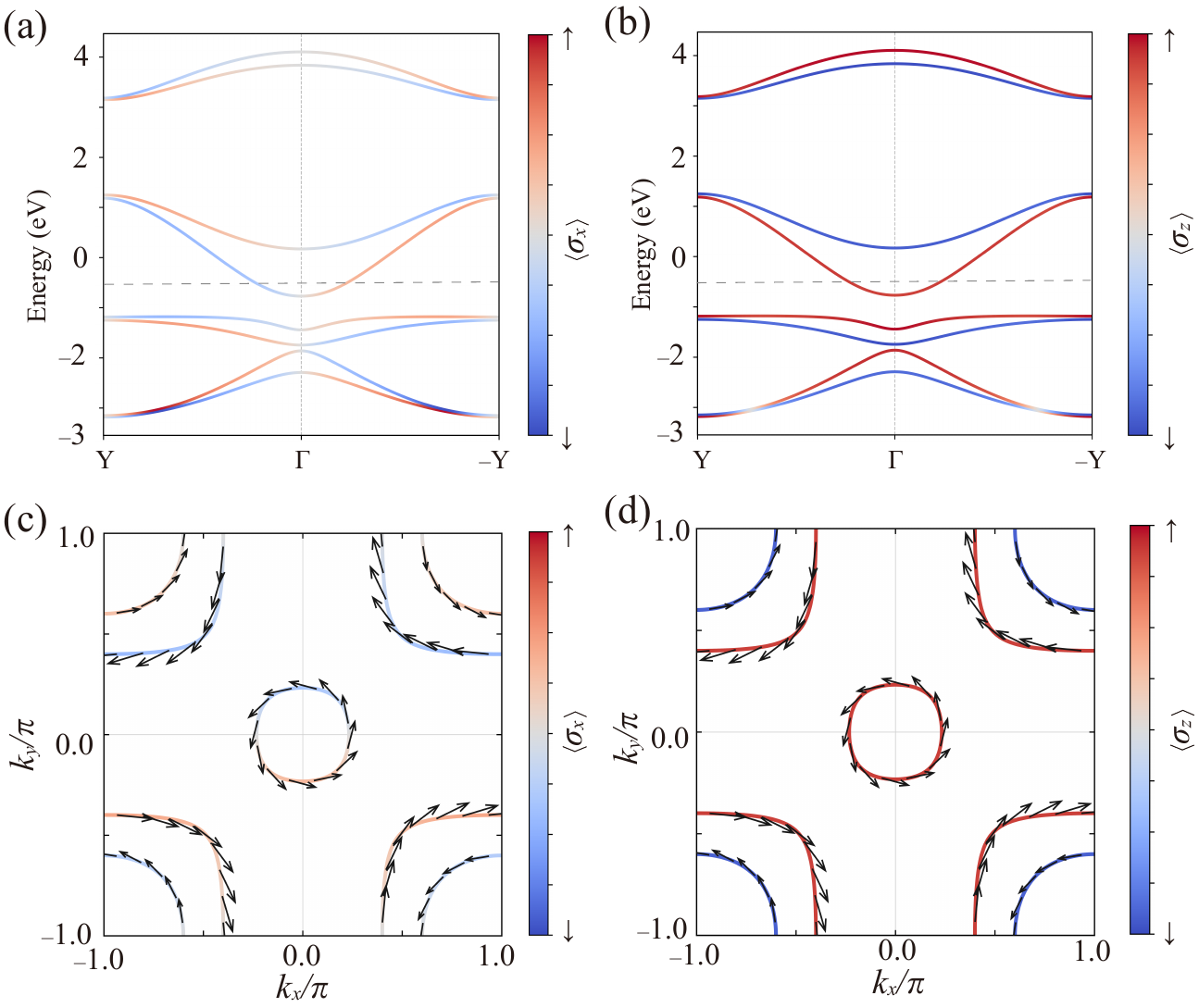}
	\caption{Spin polarization of the LCO-HF states at the red
		star in Fig.~\ref{fig2}.
		Here $\bm{s}_n(\bm{k})=\langle\bm{\sigma}\rangle_{n,\bm{k}}$
		is the spin polarization of band $n$.
		(a),(b) Band structures colored by
		$s_{n,x}=\langle\sigma_x\rangle$ and
		$s_{n,z}=\langle\sigma_z\rangle$, respectively.
		(c),(d) Constant-energy contours at $E=-0.5$ eV,
		marked by the horizontal dashed lines in (a) and (b), with colors
		indicating the same respective projections. The arrows represent
		the in-plane spin polarization
		$\bm{s}_{n,\parallel}(\bm{k})=(s_{n,x},s_{n,y})$ along each contour.
		The winding around $\Gamma$ illustrates the odd-parity in-plane
		texture, while the out-of-plane polarization is even under
		$\bm{k}\to-\bm{k}$.}
	\label{fig3}
\end{figure}

\textcolor{blue}{\emph{SLCO-induced massive Dirac magnetism.}---}
The spin polarization of the SLCO bands reveals the hybrid-parity
structure anticipated from the remaining $\mathcal B'$ symmetry.
As shown in Figs.~\ref{fig3}(a) and \ref{fig3}(b),
the HF band structures exhibit coexisting in-plane $p$-wave spin textures and out-of-plane $s$-wave textures, with $\braket{\sigma_x}$-component being odd in $\bm{k}$ while the $\braket{\sigma_z}$-component even in $\bm{k}$.

Under the SLCO phase, the Hamiltonian in Eq.\ref{Eq2} can be well approximated by a new single-particle Hamiltonian $H_0(\phi,\bm k)$, in which the LCO amounts to a phase $\phi$ in the spin-independent square-bond hopping as $t_1e^{-i\phi}$, while the inter-cell hopping $t_2$ remains real since the spontaneous current flows only within the square plaquettes. To explicitly reveal that the spin texture near $\Gamma$ corresponds exactly to a massive Dirac fermion, we apply second-order perturbation to $H_0(\phi,\bm k)$ to obtain the effective Hamiltonian near $\Gamma$ for the pair of spin subbands crossing the Fermi level (Fig.\ref{fig2}(d)):
\begin{equation} \label{Eq4}
	\begin{aligned}
		h_{\rm eff}^{(+)}(\bm k)
		={}&\left[E_+^{(0)}+B_+ k^2\right]\sigma_0
		+\alpha_+(k_y\sigma_x-k_x\sigma_y)+c_+\sigma_z,
	\end{aligned}
\end{equation}
where $\bm\sigma$ denote the spin Pauli matrices. The scalar term describes the
spin-independent kinetic energy, and $\alpha_+$ and $c_+$ correspond respectively to the Dirac velocity and mass term (see Sec.~II of SM~\cite{SM} for detailed derivation and
expressions). In the small $|\phi|$ limit, we obtain the explicit expressions: $\alpha_+\simeq-M\phi$ and $c_+\simeq-M^2\phi $. Notably, the coplanar magnetic order $M$ and LCO jointly generate the massive Dirac fermion, and both the Dirac velocity and mass term vanish for $M=0$ and $\phi=0$.

The microscopic origin of MDM can be understood as the result of interplay between LCO-induced complex hopping and coplanar non-collinear magnetic exchange. Successive local exchanges generate a spin-dependent contribution $i(\bm M_i\times\bm M_j)\cdot\bm\sigma$, which combines with the imaginary part of the LCO-induced hopping phase to produce a real spin-splitting (see Appendix A of End matter). Since the exchange fields are coplanar, their cross product produces an effective out-of-plane Zeeman field $c_+\sigma_z$ which provides the Dirac mass and causes a spin splitting of $2|c_+|$. This splitting decreases linearly with $|\phi|$ at fixed $M$ and vanishes when the $\mathcal A\mathcal B'$-protected degeneracy is recovered at $\phi = 0$. By contrast, the $\mathcal{B'}$ symmetry ensures the emergence of Dirac velocity terms in Eq.~\ref{Eq4}, and the in-plane components wind tangentially and switch their signs upon reversal of momentum from $\bm k$ to $-\bm k$ [Fig.~\ref{fig3}(c) and (d)].

\begin{figure}[t]
	\centering
	\includegraphics[width=0.48\textwidth]{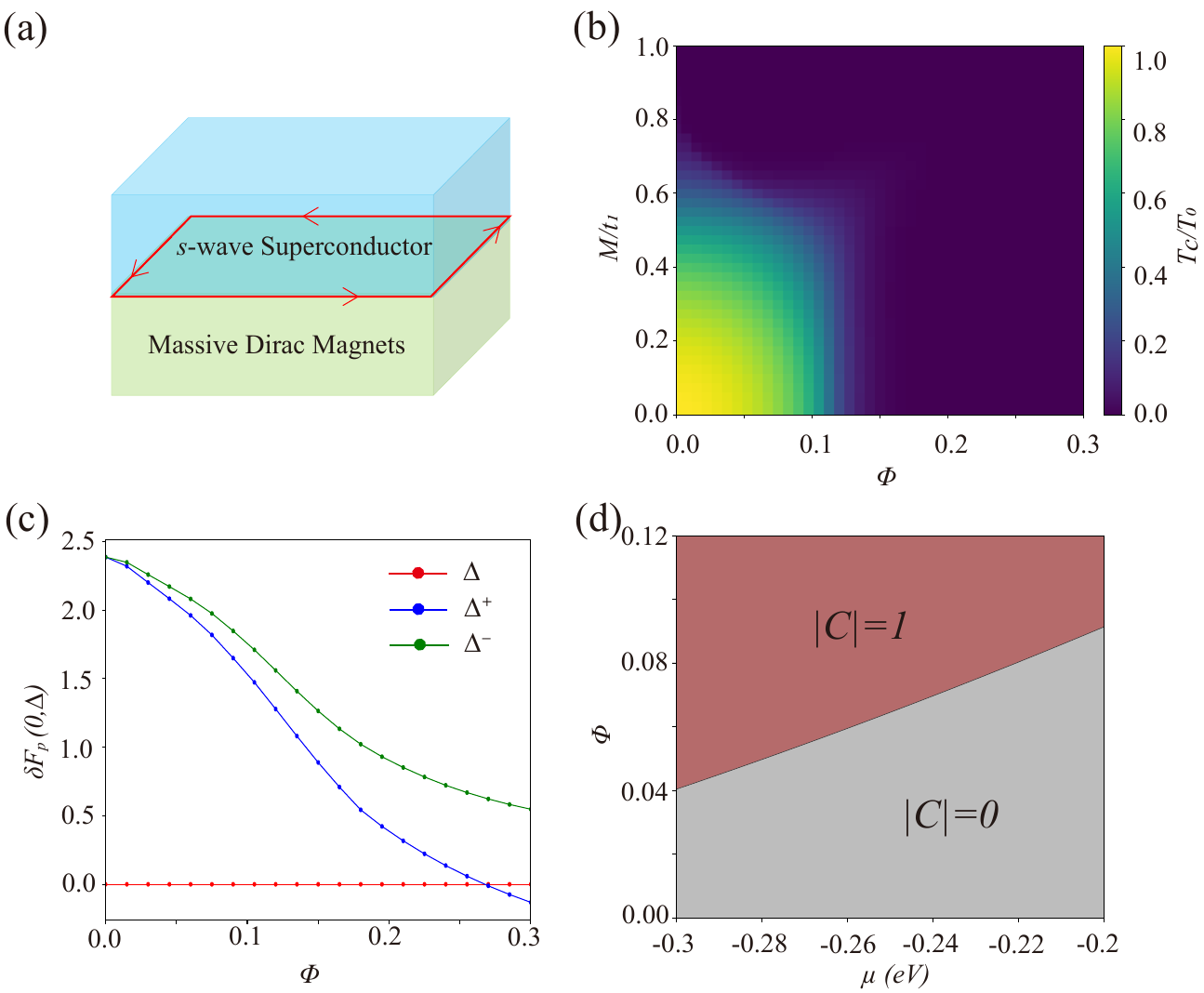}
	\caption{(a) Schematic of the new chiral TSC setup based on the SC/MDM heterostructure.
	(b) Uniform $s$-wave pairing onset temperature $T_c/T_0$ as a function of
	$M/t_1$ and $\phi$ for $U_{\rm lat}/t_1=1.5$.
	(c) Zero-temperature free-energy difference per site $\delta \mathcal{F}_p(0,\Delta)=\mathcal{F}_p(0,\Delta)-\mathcal{F}_0(0,\Delta)$ at $M/t_1=0.4$ and a common pairing amplitude $\Delta/t_1=0.05$, where red, blue, and green correspond to the different phase of pairings $p=0, \pm1$, respectively. (d) Topological phase diagram of $\mathcal{H}_{BdG}(\bm k)$ as a function of chemical potential $\mu$ and $\phi$ with the same $M$ and $\Delta$ as in (c). Panels (b)--(d) use $t_2/t_1=0.5$, with $\mu/t_1=-0.2$ in (b) and (c).}
	\label{fig4}
\end{figure}

\textcolor{blue}{\emph{Superconducting stability and chiral TSC based on SLCO.}---} Having established the presence of massive Dirac fermion described by Eq.~\eqref{Eq4}, we now discuss how the MDM state sets up the stage for chiral TSC. We note that $s$-wave superconductivity can be introduced through intrinsic pairing interactions, or more easily, via a proximity-coupled conventional superconductor as shown in Fig.~\ref{fig4}(a). For the sake of generality, we demonstrate the compatibility between MDM state and $s$-wave superconductivity by considering attractive on-site interactions and derive the SC order parameter self-consistently. 

A superconducting MDM consists of the normal-state Hamiltonian given by $H_0(\phi, \bm k)$ and on-site attractions $-U_{\rm lat}$ with $U_{\rm lat}>0$. The corresponding Bogoliubov-de Gennes(BdG) Hamiltonian reads
\begin{equation} \label{Eq5}
	\mathcal H_{\rm BdG}(\bm k)=
	\begin{pmatrix}
		H_0(\phi,\bm k)-\mu & D\otimes(i\sigma_y)\\
		-D^\dagger\otimes(i\sigma_y) & -H_0^*(\phi,-\bm k)+\mu
	\end{pmatrix},
\end{equation}
where $D=\operatorname{diag}(\Delta_A,\Delta_B,\Delta_C,\Delta_D)$ for each sublattice with
$\Delta_\alpha=-U_{\rm lat}
\langle c_{R\alpha\downarrow}c_{R\alpha\uparrow}\rangle$ in the mean-field level.
We first consider uniform $s$-wave pairing, $\Delta_\alpha=\Delta$.
The mean-field free energy at fixed $\mu$ is defined by $\mathcal F(T,\Delta)$, where $T_c(M,\phi)$ is solved by the linearized gap equation
$\left.\partial^2\mathcal F/\partial\Delta^2\right|_{\Delta=0}=0$ and the reference temperature $T_0$ is obtained at $M=\phi=0$ (SM, Sec.~IV~\cite{SM}).
Fig.~\ref{fig4}(b) shows that uniform s-wave pairing survives
over a finite range of coplanar exchange and the phase of LCO.
For weak-to-moderate LCO, $T_c$ remains appreciable over a broad
range of coplanar exchange strengths $M$, indicating that
superconductivity can coexist with both orders. As $\phi$ increases to large values, $T_c$ decreases in general, which  reflects the suppression of superconductivity under the effective gauge field introduced by LCO.

As the LCO provides an effective gauge field, it naturally raises the question of whether it generates superconducting vortices. 
To investigate the energetics regarding possible vortex formation, we fix the amplitude of SC order and compare the uniform pairing $\Delta$ ($p=0$) with two
competing plaquette-winding pairing configurations $\Delta^\pm$ ($p=\pm1$) with opposite vorticities, given by
$(\Delta_A,\Delta_B,\Delta_C,\Delta_D)^\pm=\Delta(1,\pm i,\mp i,-1)$ (See details in Sec.~IV of SM~\cite{SM}). Fig.~\ref{fig4}(c) shows that both vortex states have higher energy than the uniform pairing phase when the loop current is moderate, and the uniform $s$-wave pairing remains favorable. Based on the small loop-current phase $|\phi_{\rm HF}|\simeq0.10$ estimated from our self-consistent calculations, this indicates that a superconducting MDM or a MDM-SC heterostructure most likely favors the  uniform pairing phase.
Notably, when the LCO-induced phase is artificially tuned to be much higher than the self-consistent values with $\phi\approx0.3$, one of the vortex state becomes competitive with uniform pairing as expected [Fig.~\ref{fig4}(c)]. For such a large LCO-induced phase, our self-consistent calculations indicate the pairing amplitude $\Delta$ would also have been strongly suppressed [Fig.~\ref{fig4}(b)]. This further suggests that vortex formation is unlikely to occur in a superconducting MDM or MDM-SC heterostructure.



We now study chiral TSC in the regime where the MDM coexists with $s$-wave superconductivity (yellow region in Fig.\ref{fig4}(b)). The particle--hole symmetry of Eq.~\ref{Eq5} is represented by $\Xi=\tau_x\mathcal{K}$, where $\tau_x$ exchanges the electron and hole sectors and $\mathcal{K}$ denotes complex conjugation. For generic nonzero $M$ and $\phi$, time-reversal and chiral symmetries are absent, reflecting the system in class D. The calculated phase diagram of Eq.~\ref{Eq5} as a function of $\mu$ and $\phi$ is shown in Fig~\ref{fig4} (d), which reveals a fully gapped chiral TSC phase with $C_{\rm BdG}=1$ over a finite parameter region. The edge spectrum of a 1D strip geometry of the system further reveals gapless chiral Majorana edge modes traversing the bulk gap (SM, Sec. IV~\cite{SM}). 

\textcolor{blue}{\emph{Conclusion and Discussions.}---} From the symmetry point of view, our proposed MDM state distinguishes itself fundamentally with existing unconventional coplanar magnetism. Previous studies of coplanar hybrid-parity magnets in Ref.~\cite{luo2026unconventional} retain the anti-unitary symmetry $\mathcal A=[C_{2\perp}\mathcal T\Vert E]$, which enforces a single odd-parity spin component and precludes the two-dimensional Dirac crossing required for MDM. Our work, by contrast, demonstrates that SLCO breaks $\mathcal A$ while preserving $\mathcal B=[C_{2\perp}\Vert\mathcal P]$, enabling two orthogonal odd-parity spin components and a momentum-independent even-parity Dirac mass in the coplanar magnetic structure.

An important implication of MDM is its simple architecture for realizing chiral TSC. Proximity-induced SOC at graphene/TMD interfaces can also generate Rashba-like spin textures with out-of-plane polarization~\cite{masseroni2024spin,saito2016superconductivity}. However, this conventional approach relies on strong relativistic SOC and interface engineering. Conventional Rashba-Zeeman schemes use an external field to generate the Zeeman mass required for topology ($m_Z>\sqrt{\mu^2+\Delta^2}$), which inevitably suppresses superconductivity~\cite{zhu2021discovery}. In contrast, MDM hosts both Rashba-like spin-momentum locking and a finite Zeeman term within one single material. This provides a particularly appealing route to chiral TSC in magnetic materials without any SOC. Importantly, we predict that the MDM state coexists with uniform $s$-wave pairing, and also avoids trivial vortex bound states that are often undesirable for probing Majorana modes~\cite{qi2010chiral}.

In the normal state, the emergence of massive Dirac fermion under SLCO also induces finite Berry curvature and orbital magnetic moments (SM, Sec. III~\cite{SM}), which generates intrinsic anomalous Hall effects and orbital magnetization, offering complementary electrical and magnetic probes of MDM. We further point out that our symmetry analysis for MDM applies generally to all magnetic systems, and it is not restricted to specific lattice geometry or microscopic mechanism. Any coplanar compensated anti-ferromagnet that preserves $\mathcal B$ while breaking $\mathcal A$, $\mathcal S$ and inversion $\mathcal P$ can accommodate the desired MDM. Such symmetry engineering does not rely exclusively on SLCO discussed here, which can be achieved through appropriate symmetry-breaking conditions. Candidate materials such as CeMnAsO and Na$_3$Co$_2$SbO$_6$~\cite{zhang2015spin, gu2024plane, yan2019magnetic}, whose coplanar antiferromagnetic order has $\mathcal{PT}$-symmetry and allows $\mathcal B$ in the non-relativistic limit, may provide promising material platforms for realizing the proposed MDM state.

\textcolor{blue}{\emph{Acknowledgement.}---} The authors thank Marcel Franz for inspiring discussions. B.T.Z. acknowledges the support of NSFC-Young Scientists Fund through Grant No.12504194, Guangdong Provincial Quantum Science Strategic Initiative (Grant No. GDZX2501004), Guangdong Provincial Talents Program 2025D03J0006, and Start-up Fund of HKUST(GZ) through Grant No. G0101000263. J. Zou acknowledges the support of the National Natural Science Foundation of China (Grant No. 12404182).

\bibliography{arXiv}  

	\onecolumngrid
	\begin{center}
		\large\bfseries End Matter
	\end{center}
	\twocolumngrid
	\phantomsection
	\label{sec:end-matter}
    \appendix
    
	\EMappendix{The microscopic orgin of out-of-plane spin splitting}--- SLCO distinguishes the two senses of orbital circulation on a square. The coplanar exchange texture couples opposite electron spins to opposite orbital channels, converting this orbital asymmetry into a spin splitting at $\Gamma$. To see how its direction is selected, write the on-site exchange as
	$V=\sum_i |i\rangle\langle i|\otimes V_i$, with
	$V_i=\bm M_i\cdot\bm\sigma$. Using
	$\sigma_a\sigma_b=\delta_{ab}\sigma_0+
	i\sum_c\epsilon_{abc}\sigma_c$, their product is
	\begin{equation}
		\begin{aligned}
			V_iV_j
			&=\sum_{a,b}M_i^aM_j^b\sigma_a\sigma_b\\
			&=(\bm M_i\cdot\bm M_j)\sigma_0
			+i(\bm M_i\times\bm M_j)\cdot\bm\sigma.
		\end{aligned}
		\label{eq:em-pauli-product}
	\end{equation}
	The cross product follows from $(\bm M_i\times\bm M_j)_c =\sum_{a,b}\epsilon_{cab}M_i^aM_j^b$ and $\epsilon_{cab}=\epsilon_{abc}$. For coplanar magnet, it points along $z$.

	Next, we use the perturbation theory to analyze the spin splitting. For an isolated orbital eigenstate $|u\rangle$ of the spin-independent
	Hamiltonian at $\Gamma$, the first-order exchange is $\sum_i |u_i|^2 V_i=0$ - the four sites have equal weight and their exchange fields sum to zero. To second order, virtual transitions to the remaining orbitals give
	\begin{equation}
		\begin{aligned}
			\delta h_u^{(2)}
			&=\sum_{i,j}K_{ij}V_iV_j,\\
			K_{ij}
			&=\sum_{\ell\ne u}
			\frac{u_i^*u_{\ell i}u_{\ell j}^*u_j}
			{\epsilon_u-\epsilon_\ell}.
		\end{aligned}
		\label{eq:em-virtual-exchange}
	\end{equation}
	Here $u_i=\langle i|u\rangle$,
	$u_{\ell i}=\langle i|u_\ell\rangle$, and $\epsilon_u,\epsilon_\ell$
	are orbital energies at the same momentum. Combining the two exchange sequences therefore yields
	\begin{equation}
		\begin{aligned}
			\delta h_{ij}
			&=K_{ij}V_iV_j+K_{ij}^*V_jV_i\\
			&=2\operatorname{Re}K_{ij}
			(\bm M_i\cdot\bm M_j)\sigma_0\\
			&\quad-2\operatorname{Im}K_{ij}
			(\bm M_i\times\bm M_j)\cdot\bm\sigma.
		\end{aligned}
		\label{eq:em-reverse-paths}
	\end{equation}
	where hermiticity gives $K_{ji}=K_{ij}^*$. The first term shifts the spin-independent energy. The second term produces a real spin splitting when the orbital propagation has an imaginary part. At $\Gamma$, real orbital hopping permits real orbital eigenvectors and hence real $K_{ij}$. SLCO supplies complex orbital amplitudes, whose circulation-dependent imaginary parts reverse sign between opposite domains. Thus, noncollinear coplanar exchange and SLCO together generate an effective out-of-plane field.
	
	For our texture, the moments along $A\to B\to D\to C\to A$ are $(-M\hat{\bm x},M\hat{\bm y}, M\hat{\bm x},-M\hat{\bm y})$. Each adjacent pair has $(\bm M_i\times\bm M_j)_z=-M^2$ in this orientation, whereas opposite-site pairs have zero cross product.
    For the orbital branch associated with $h_{\mathrm{eff}}^{(+)}$, the second-order exchange contribution to the mass is therefore
	\begin{equation}
		c_+^{(2)}
		=-2\sum_{i<j}\operatorname{Im}K_{ij}^{(+)}(\Gamma)
		(\bm M_i\times\bm M_j)_z,
		\label{eq:em-path-mass}
	\end{equation}
	where $K_{ij}^{(+)}$ is evaluated for that branch. For weak SLCO, the imaginary part is linear in $\phi$, yielding $c_+^{(2)}\propto M^2\phi$. This identifies the microscopic origin of the out-of-plane mass. The explicit coefficient $c_+$ and the momentum-dependent effective Hamiltonian are obtained by the $\bm k\cdot\bm p$ projection
	in Sec.~II of the SM~\cite{SM}.

\onecolumngrid
\clearpage
\normalsize
\setlength{\textheight}{24cm}
\setlength{\textwidth}{18cm}
\setlength{\parskip}{0pt}
\allowdisplaybreaks
\setcounter{equation}{0}
\setcounter{figure}{0}
\renewcommand{\theequation}{S\arabic{equation}}
\renewcommand{\thefigure}{S\arabic{figure}}
\renewcommand{\theHequation}{supp.\arabic{equation}}
\renewcommand{\theHfigure}{supp.\arabic{figure}}

\makeatletter
\newcommand{\SMcite}[1]{%
  \begingroup
  \@fileswfalse
  \renewcommand{\citenumfont}[1]{S##1}%
  \cite{#1}%
  \endgroup}
\makeatother

\newcommand{\Tr}{\operatorname{Tr}}
\newcommand{\bR}{\bm R}
\newcommand{\bk}{\bm k}
\newcommand{\ii}{\mathrm{i}}
\newcommand{\kb}{k_{\mathrm B}}
\newcommand{\Iloop}{I_{\mathrm{loop}}}
\renewcommand{\hc}{\mathrm{h.c.}}

\pdfbookmark[0]{Supplemental Material}{supplement}
\begin{center}
  \large\bfseries Supplemental Material:\\[0.4em]
  Spontaneous Loop-Current-Order-Induced Massive Dirac Magnetism and Chiral Topological Superconductivity
\end{center}

\section{I. Hartree-Fock calculations}
In this section, we formulate the self-consistent Hartree--Fock (HF)
calculation of interaction-driven loop-current order on the square--octagon
lattice in a fixed coplanar magnetic background. Each primitive cell contains
four sites, labeled $\alpha\in\{A,B,C,D\}$, with one spinful orbital per site.
The Hubbard Hamiltonian with the nearest-neighbor interaction reads
\begin{equation}
\hat H=\hat H_t+\hat H_M+\hat H_V,
\label{eq:lc-hamiltonian}
\end{equation}
where the bare hopping amplitudes are real:
\begin{align}
\hat H_t={}&\sum_{\bR}\Big[
t_1\big(c_{\bR A}^\dagger c_{\bR B}
+c_{\bR B}^\dagger c_{\bR D}
+c_{\bR D}^\dagger c_{\bR C}
+c_{\bR C}^\dagger c_{\bR A}\big)\nonumber\\
&\hspace{17mm}+t_2\big(c_{\bR D}^\dagger c_{\bR+\bm a_x,A}
+c_{\bR B}^\dagger c_{\bR+\bm a_y,C}\big)+\hc\Big],
\label{eq:lc-bare-hopping}\\
\hat H_M={}&M\sum_{\bR,\alpha}
c_{\bR\alpha}^\dagger(\bm n_\alpha\cdot\bm\sigma)c_{\bR\alpha},
\label{eq:lc-magnetic-background}
\end{align}
here $\hat n_{\bR\alpha}=\sum_\sigma
c^\dagger_{\bR\alpha\sigma}c_{\bR\alpha\sigma}$ with the site degree of freedom $\alpha$ and exchange field is defined by $(\bm n_A,\bm n_B,\bm n_C,\bm n_D)
=(-\hat{\bm x},\hat{\bm y},-\hat{\bm y},\hat{\bm x})$. The inter-cell hopping vectors are defined by $\bm a_x$ and $\bm a_y$ and $\bm\sigma$ denotes the Pauli matrices.
The directions $\bm n_\alpha$ and the amplitude $M$ are prescribed inputs.
The electronic spin expectation values can change during the calculation,
but they are not used to update the prescribed exchange field.

The nearest-neighbor density--density repulsions on the two types of
hopping bonds are included:
\begin{align}
\hat H_V={}&V_1\sum_{\bR}
\big(\hat n_{\bR A}\hat n_{\bR B}
+\hat n_{\bR B}\hat n_{\bR D}
+\hat n_{\bR D}\hat n_{\bR C}
+\hat n_{\bR C}\hat n_{\bR A}\big)\nonumber\\
&+V_2\sum_{\bR}
\big(\hat n_{\bR D}\hat n_{\bR+\bm a_x,A}
+\hat n_{\bR B}\hat n_{\bR+\bm a_y,C}\big).
\label{eq:lc-interaction-real}
\end{align}
Here, $V_1$ acts on the intra-square bonds and $V_2$ on the inter-square
bridge bonds. The subscripts distinguish these bond types, $V_2$ does not
denote a next-nearest-neighbor interaction.

For subsequent expressions, the six directed representatives of these
bonds are specified by $(\alpha_b,\beta_b,\bm\delta_b)$:
\begin{equation}
\mathcal B=\{(A,B,0),(B,D,0),(D,C,0),(C,A,0),
(D,A,\bm a_x),(B,C,\bm a_y)\}.
\label{eq:lc-bond-list}
\end{equation}
The first four entries have $(t_b,V_b)=(t_1,V_1)$ for the intra-cell and the last two
$(t_b,V_b)=(t_2,V_2)$ for the inter-cell. 

We use the periodic Bloch convention
$c_{\bR\alpha\sigma}=\frac{1}{\sqrt{N}}
\sum_{\bk}e^{i\bk\cdot\bR}c_{\bk\alpha\sigma}$, where $N$ is the number
of primitive cells. In the Bloch basis
$\Psi_{\bk}=(c_{\bk A\uparrow},c_{\bk A\downarrow},
c_{\bk B\uparrow},c_{\bk B\downarrow},
c_{\bk C\uparrow},c_{\bk C\downarrow},
c_{\bk D\uparrow},c_{\bk D\downarrow})^T$, the bare terms satisfy
$\hat H_t+\hat H_M=\sum_{\bk}\Psi_{\bk}^\dagger
[h_t(\bk)+h_M]\Psi_{\bk}$, with
\begin{equation}
    \begin{aligned}
h_t(\bk)&=
\begin{pmatrix}
0&t_1&t_1&t_2e^{-\ii k_x}\\
t_1&0&t_2e^{\ii k_y}&t_1\\
t_1&t_2e^{-\ii k_y}&0&t_1\\
t_2e^{\ii k_x}&t_1&t_1&0
\end{pmatrix}\otimes\sigma_0,\\
h_M&=M\operatorname{diag}(-\sigma_x,\sigma_y,-\sigma_y,\sigma_x).
\end{aligned}
\end{equation}
Here $k_x=\bk\cdot\bm a_x$ and $k_y=\bk\cdot\bm a_y$.
Eq.~\eqref{eq:lc-interaction-real} becomes
\begin{equation}
\hat H_V=\frac{1}{N}\sum_{b\in\mathcal B}V_b
\sum_{\bk,\bk',\bm q}\sum_{\sigma,\sigma'}
e^{i\bm q\cdot\bm\delta_b}
c^\dagger_{\bk+\bm q,\alpha_b\sigma}c_{\bk\alpha_b\sigma}
c^\dagger_{\bk'-\bm q,\beta_b\sigma'}c_{\bk'\beta_b\sigma'}.
\label{eq:lc-interaction-k}
\end{equation}

We restrict the normal-state mean fields to primitive-cell periodicity
and define the one-body density matrix by $P_{\alpha\sigma,\beta\sigma'}(\bk)
=\left\langle c^\dagger_{\bk\alpha\sigma}
c_{\bk\beta\sigma'}\right\rangle$. For $b=(\alpha_b,\beta_b,\bm\delta_b)$,
let $i_b=(\bR,\alpha_b)$ and $j_b=(\bR+\bm\delta_b,\beta_b)$.
The site and bond contractions entering the decoupling are
\begin{align}
n_\alpha&=\langle\hat n_{\bR\alpha}\rangle
=\frac{1}{N}\sum_{\bk,\sigma}P_{\alpha\sigma,\alpha\sigma}(\bk),
\label{eq:lc-density-sites}\\
(Q_b)_{\sigma\sigma'}&=
\left\langle c^\dagger_{j_b,\sigma'}c_{i_b,\sigma}\right\rangle
=\frac{1}{N}\sum_{\bk}e^{-i\bk\cdot\bm\delta_b}
P_{\beta_b\sigma',\alpha_b\sigma}(\bk).
\label{eq:lc-bond-density}
\end{align}
The spin trace is $\Tr_\sigma Q_b=\sum_\sigma(Q_b)_{\sigma\sigma}
=\sum_\sigma\langle c^\dagger_{j_b,\sigma}c_{i_b,\sigma}\rangle$.

The Hartree term is diagonal in both site and spin indices:
\begin{equation}
\hat H_H=\sum_{\bk}\Psi_{\bk}^\dagger h_H\Psi_{\bk}=\sum_{\bk,\alpha,\sigma}v_\alpha^H
c^\dagger_{\bk\alpha\sigma}c_{\bk\alpha\sigma},
\label{eq:lc-hartree}
\end{equation}
where $h_H=\operatorname{diag}(v_A^H,v_B^H,v_C^H,v_D^H)\otimes\sigma_0$ with the explicit potentials
\begin{equation}
\begin{aligned}
v_A^H&=V_1(n_B+n_C)+V_2n_D,&
v_B^H&=V_1(n_A+n_D)+V_2n_C,\\
v_C^H&=V_1(n_A+n_D)+V_2n_B,&
v_D^H&=V_1(n_B+n_C)+V_2n_A.
\end{aligned}
\label{eq:lc-hartree-explicit}
\end{equation}

The Fock term changes intersite hopping and can be off-diagonal in spin:
\begin{align}
\hat H_F={}&-\sum_{\bk,b,\sigma,\sigma'}V_b
\left[e^{i\bk\cdot\bm\delta_b}(Q_b)_{\sigma\sigma'}
c^\dagger_{\bk\alpha_b\sigma}c_{\bk\beta_b\sigma'}+\hc\right]
\label{eq:lc-fock}\\
={}&-\frac{1}{N}\sum_{\bk,\bk',b,\sigma,\sigma'}V_b
\left[e^{i(\bk-\bk')\cdot\bm\delta_b}
P_{\beta_b\sigma',\alpha_b\sigma}(\bk')
c^\dagger_{\bk\alpha_b\sigma}c_{\bk\beta_b\sigma'}+\hc\right],
\label{eq:lc-fock-density}
\end{align}
The Fock operator is
$\hat H_F=\sum_{\bk}\Psi_{\bk}^\dagger h_F(\bk)\Psi_{\bk}$, with
$2\times2$ spin blocks $[h_F(\bk)]_{\alpha_b,\beta_b} =-V_be^{\ii\bk\cdot\bm\delta_b}Q_b$.
Thus, the full HF Hamiltonian is $\hat H_{\rm HF} =\sum_{\bk}\Psi_{\bk}^\dagger h_{\rm HF}(\bk)\Psi_{\bk},$ where $h_{\rm HF}(\bk)=h_t(\bk)+h_M+h_H+h_F(\bk)$.
The Fock term renormalizes the directed hopping to
$T_b=t_b\sigma_0-V_bQ_b$.

Let $\varepsilon_{\bk\ell}$ and $u_{\bk\ell}$ be the eigenvalue and
normalized eigenvector of $h_{\rm HF}(\bk)$ for band $\ell$, with
$f_{\bk\ell}=[1+e^{\beta(\varepsilon_{\bk\ell}-\mu)}]^{-1}$ and
$\beta=(\kb T)^{-1}$. The self-consistent mean fields satisfy
Eqs.~\eqref{eq:lc-density-sites} and \eqref{eq:lc-bond-density} with
$P_{\alpha\sigma,\beta\sigma'}(\bk)=
\sum_\ell f_{\bk\ell}u_{\bk\ell,\alpha\sigma}^*
u_{\bk\ell,\beta\sigma'}$. The filling
$\nu=N_k^{-1}\sum_{\bk,\ell}f_{\bk\ell}$ fixes $\mu$ separately for
each branch. The charge-bond order (CBO) and loop-current order (LCO)
parameters on the directed bond $b$ are
\begin{equation}
\begin{aligned}
\Delta_b^{\rm CBO}
&=\sum_\sigma\left\langle
c^\dagger_{i_b,\sigma}c_{j_b,\sigma}
+c^\dagger_{j_b,\sigma}c_{i_b,\sigma}\right\rangle
=2\operatorname{Re}\!\left(\Tr_\sigma Q_b\right),\\
\Delta_b^{\rm LCO}
&=\ii\sum_\sigma\left\langle
c^\dagger_{i_b,\sigma}c_{j_b,\sigma}
-c^\dagger_{j_b,\sigma}c_{i_b,\sigma}\right\rangle
=2\operatorname{Im}\!\left(\Tr_\sigma Q_b\right).
\end{aligned}
\label{eq:lc-current}
\end{equation}
Alternating CBO corresponds to a staggered modulation of
$\Delta_b^{\rm CBO}$ along the square bonds
$\mathcal B_\square=\{AB,BD,DC,CA\}$. The charge current from $i_b$ to
$j_b$ is $I_b=-(e t_b/\hbar)\Delta_b^{\rm LCO}$, where $e>0$, and the
mean current around the square is $\Iloop=\tfrac14\sum_{b\in\mathcal B_\square} I_b$.
The continuity equation involves the bare hopping $t_b$ because the
density interaction and the on-site exchange commute with the local density.

At self-consistency the internal energy per cell is given by the
Wick expectation of $\hat H$ or, equivalently, by the occupied
HF spectrum with the double-counting correction. With trace over
site and spin indices $\Tr$ and $P^T$ the transpose of $P$, it reads
\begin{equation}
\begin{aligned}
E_{\rm HF} &=\frac{1}{N_k}\sum_{\bk}
  \Tr\!\left[
  \left(h_t(\bk)+h_M+\frac12[h_H+h_F(\bk)]\right)P^T(\bk)
  \right].
\end{aligned}
\label{eq:lc-energy-eigenvalues}
\end{equation}
The Helmholtz free energy per cell is $F_{\rm HF}=E_{\rm HF}-TS,$ where $S=-\frac{\kb}{N_k}\sum_{\bk,\ell} \big[f_{\bk\ell}\ln f_{\bk\ell} +(1-f_{\bk\ell})\ln(1-f_{\bk\ell})\big]$.

To explore competing HF solutions, we first construct an
$\mathcal A=\sigma_xK$-symmetric reference
$\{n_\alpha^{\rm ref},Q_b^{\rm ref}\}$ from the noninteracting density
matrix, applying $Q_b\mapsto\tfrac12(Q_b+\sigma_xQ_b^*\sigma_x)$
at each iteration. Unrestricted runs are then initialized with
$n_\alpha^{\rm ini}=n_\alpha^{\rm ref}+\delta n_\alpha$ and
$Q_b^{\rm ini}=Q_b^{\rm ref}+\delta Q_b$, using the unperturbed
reference and charge-current, spin-current, charge-density, and random
perturbations. 
The current-carrying guesses use $\delta n_\alpha=0$ and
$\delta Q_b=\ii a\chi_b\sigma_\gamma$, where $\sigma_\gamma$ denotes the spin Pauli matrices and $\chi_b$ equals one on the directed square bonds and zero on the bridge bonds.
The choice $\gamma=0$ seeds charge circulation, with the sign of $a$
selecting its direction, while $\gamma=x,z$ seeds spin currents.
The charge-density guess uses $\delta Q_b=0$ and
$\sum^4_\alpha \delta{n_\alpha} = 0$.
Random guesses take $\delta n_\alpha=r(\xi_\alpha-\bar\xi)$ and
$\delta Q_b=r(X_b+\ii Y_b)$ for all of bonds, where $\xi_\alpha$ and the entries of
the real $2\times2$ matrices $X_b,Y_b$ are independent standard normal
variables and $\bar\xi=\tfrac14\sum_\alpha\xi_\alpha$.
The real coefficients $a,c,r$ set the perturbation amplitudes.

\begin{figure}[t]
	\centering
	\includegraphics[width=1\textwidth]{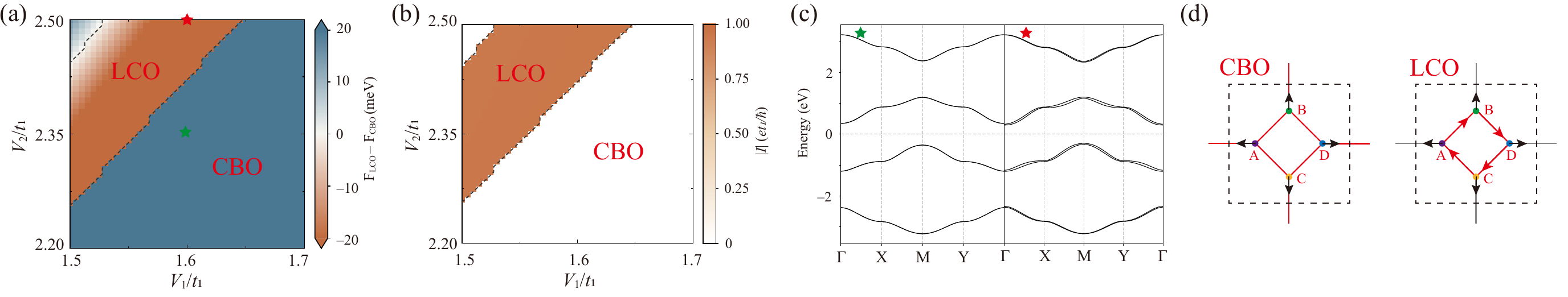}
	\caption{ (a) Self-consistent HF phase diagram at $M/t_1=0.2$, $t_2/t_1=0.25$, filling $\nu=4$ electrons per cell with zero bare flux. (b) The corresponding charge current $|I_b|$ induced by LCO state. (c) The HF band structures for the CBO and LCO, respectively. (d) The schematic of charge configurations for CBO and LCO in the real space, where the red color presents real bond charge for CBO and the red arrows denote directions of current flows for LCO. Here, the effective value of LCO phase is $\phi_{HF}\approx \pm 0.26$. }
	\label{fig1_1.1}
\end{figure}

Fig.~\ref{fig1_1.1}(a) and (b) present the self-consistent HF phase
diagram and the corresponding bond-current magnitude for
$M/t_1=0.2$, $t_2/t_1=0.25$, and filling $\nu=4$.
LCO remains energetically favored over a finite region toward larger
$V_2$ and smaller $V_1$, demonstrating its persistence beyond the
parameter set considered in the main text.
This region supports finite bond currents despite the absence of
bare orbital flux, confirming their spontaneous origin.
The band structures at the green and red stars, shown in
Fig.~\ref{fig1_1.1}(c), correspond to the CBO and LCO states,
respectively, and exhibit the lifting of band degeneracy upon the
onset of LCO.
Figure~\ref{fig1_1.1}(d) illustrates the associated real-space
bond-charge and circulating-current patterns.
The two opposite current circulations correspond to effective
square-bond phases $\phi_{\rm HF}\approx\pm0.26$.

\section{II. Effective \texorpdfstring{$\bm k \cdot \bm p$}{k.p} Hamiltonian at $\Gamma$ point}

The effective model is derived from a single-particle reference
Hamiltonian $\hat H_0(\phi,\bm k)$, defined in the main text, with the
prescribed coplanar exchange fields of Sec.~I. LCO enters
$\hat H_0(\phi,\bm k)$ through an imposed phase in the
spin-independent hopping. This construction provides a minimal
description of the HF band splitting and spin texture near $\Gamma$;
it is not a projection of the self-consistent HF Hamiltonian.
Along $A\to B\to D\to C\to A$, each square bond has hopping
$t_1e^{-\ii\phi}$ in the $c^\dagger_{i_b}c_{j_b}$ convention.
The bridge hopping remains $t_2$. The HF solutions can supply a phase
estimate for comparison with this reference model:
let $T_b^{(0)}=\tfrac12\Tr_\sigma T_b
=t_b-V_b\Tr_\sigma Q_b/2$ be the spin-independent HF hopping. A uniform
square-bond phase is estimated by
$\phi=\phi_{\rm HF}=-\arg\!\left[\frac14
\sum_{b\in\mathcal B_\square}T_b^{(0)}\right].$ For the parameters $M/t_1=0.4$, $t_2/t_1=0.5$ in the main text, the estimated value of LCO phase is $\phi=\phi_{HF} \approx \pm 0.1$ for the opposite-circulation initial guesses. Fig~\ref{fig2_1.1} (a) and (b) show the single-particle band structure with the same parameter for the interacting Hamiltonian.

The single-particle Hamiltonian $\hat H_0(\phi,\bm k)$ reads 
\begin{equation}
\begin{aligned}
&\hat H_0(\phi,\bm k)=h_{\text {orb }}(\mathbf{k}) \otimes \sigma_0+M \operatorname{diag}\left(-\sigma_x, \sigma_y,-\sigma_y, \sigma_x\right),\\
&h_{\mathrm{orb}}(\mathbf{k})=\left(\begin{array}{cccc}
0 & t_1 e^{-i \phi} & t_1 e^{i \phi} & t_2 e^{-i k_x} \\
t_1 e^{i \phi} & 0 & t_2 e^{i k_y} & t_1 e^{-i \phi} \\
t_1 e^{-i \phi} & t_2 e^{-i k_y} & 0 & t_1 e^{i \phi} \\
t_2 e^{i k_x} & t_1 e^{i \phi} & t_1 e^{-i \phi} & 0
\end{array}\right) .
\end{aligned}
\end{equation}
where the spinor basis is
$ \Psi_{\bk}=
 (c_{A\uparrow},c_{A\downarrow},
  c_{B\uparrow},c_{B\downarrow},
  c_{C\uparrow},c_{C\downarrow},
 c_{D\uparrow},c_{D\downarrow})^{T}$ and $c_{\alpha\sigma}\equiv c_{\bk,\alpha,\sigma}$ annihilates an electron on sublattice $\alpha\in\{A,B,C,D\}$ with physical spin
$\sigma\in\{\uparrow,\downarrow\}$. $\sigma_i$ are Pauli matrices acting on spin. The $t_1$ term builds the small square as the intra-square complex hopping, while $t_2$ produces the inter-square bridges and hence the large octagons. 
Keeping the hopping magnitudes at their bare values isolates the effect
of the LCO phase on the coplanar magnet. Let $u=t_1\cos\phi$ and
$\kappa=t_1\sin\phi$. We define
$\ket{X_\pm}=(\ket{A}\pm\ket{D})/\sqrt2$ and
$\ket{Y_\pm}=(\ket{B}\pm\ket{C})/\sqrt2$ and use the new orbital order
$(X_+,Y_+, X_-,Y_-)$ to get the effective Hamiltonian near the $\Gamma$ point. The orbital unitary $U_{\rm orb}$ has these four orbitals as its columns in the original $(A,B,C,D)$ basis
\begin{equation}
U_{\rm orb}=\frac{1}{\sqrt{2}}
\begin{pmatrix}
1&0&1&0\\
0&1&0&1\\
0&1&0&-1\\
1&0&-1&0
\end{pmatrix},
\label{eq:Uorb}
\end{equation}

In this order the retained space is $P=(X_+,Y_+)$ and the space to be
eliminated is $Q=(X_-,Y_-)$. Let $\rho_i$ act on the two orbital
components in either space and $\sigma_i$ on spin. Writing
$D_{\bk}=\operatorname{diag}(\cos k_x,\cos k_y)$, the exact transformed
blocks are
\begin{equation}
\begin{aligned}
\widetilde H(\bk)&=
\begin{pmatrix}
H_P(\bk)\otimes \sigma_0&V^\dagger(\bk)\\
V(\bk)&H_Q(\bk)\otimes \sigma_0
\end{pmatrix},\\
H_P(\bk)&=t_2D_{\bk}+2u\rho_x,\qquad
H_Q(\bk)=-t_2D_{\bk}+2\kappa\rho_y,\\
V(\bk)&=\operatorname{diag}\big(
-M\sigma_x-\ii t_2\sin k_x\,\sigma_0,\,
M\sigma_y+\ii t_2\sin k_y\,\sigma_0\big).
\end{aligned}
\label{Eq16}
\end{equation}
Here $\widetilde H=(U_{\rm orb}^\dagger\otimes\sigma_0)
\hat H_{0}(\phi)(U_{\rm orb}\otimes\sigma_0)$ and $V=H_{QP}$.
At $\bk=\Gamma+\bm q$, expand $\sin k_i=q_i+O(q_i^3)$ and
$\cos k_i=1-q_i^2/2+O(q_i^4)$. The zero-order orbital block in $P$
has eigenstates $\ket{P_\lambda}=(\ket{X_+}+\lambda\ket{Y_+})/\sqrt2$
and energies $\epsilon_\lambda=t_2+2\lambda u$, with
$\lambda=\pm1$, labeling the two orbital branches split by finite $\kappa$. Here, we are only concerned with the two active spin states associated
with a single orbital eigenstate at $\Gamma$ for the $\lambda=+$, which has the basis $(P_+\uparrow,P_+\downarrow)$.

The lower row of the block eigenvalue equation gives
$\psi_Q=[(E\rho_0-H_Q)^{-1}\otimes\sigma_0]V\psi_P$.
Inserting this into $(H_P\otimes\sigma_0)\psi_P+V^\dagger\psi_Q=E\psi_P$
gives the energy-dependent operator
\begin{equation}
H_{\rm eff,P}(E)
=H_P\otimes\sigma_0+
V^\dagger\big[(E\rho_0-H_Q)^{-1}\otimes\sigma_0\big]V.
\label{eq:exact}
\end{equation}
We count $M$ and $q_i$ as first order at fixed nonzero $\phi$. Since
$V$ is first order, inserting the second-order energy shift or the
quadratic term of $H_Q$ into the resolvent gives fourth-order of momentum
contributions. We therefore evaluate the resolvent at
$E=\epsilon_+$ with $H_{Q,0}=-t_2\rho_0+2\kappa\rho_y$. The
off-diagonal mixing between the two $P$ orbital branches first appears
at second order, so its feedback on the energy of an isolated branch
also starts at fourth order. After diagonalizing Eq.~\ref{eq:exact} with $\ket{P_{+}}$, which can be simplified as $h_{\mathrm{eff}}^{(+)}(\bm q) =H_{PP}^{(+)}(\bm q) +W_+^\dagger(R_+\otimes s_0)W_+$.

Let $\Lambda_+=\epsilon_++t_2$ and
$\mathcal D_+=\Lambda_+^2-4\kappa^2$. Projection onto the
retained orbital gives the direct term, resolvent, and coupling
\begin{equation}
\begin{aligned}
H_{PP}^{(+)}(\bm q)
&=\left(\epsilon_+-\frac{t_2}{4}q^2\right)\sigma_0, \\
R_+&=(\epsilon_+\rho_0-H_{Q,0})^{-1}
=\frac{\Lambda_+\rho_0+2\kappa\rho_y}{\mathcal D_+},\\
W_+ &=V\ket{P_+}=\frac{1}{\sqrt2}
\begin{pmatrix}
-M\sigma_x-\ii t_2q_x\sigma_0\\
M\sigma_y+\ii t_2q_y\sigma_0
\end{pmatrix},
\end{aligned}
\label{Eq25}
\end{equation}
where $q^2=q_x^2+q_y^2.$ The two orbital components enter the direct term with equal weight. For the virtual term $W_+^\dagger(R_+\otimes\sigma_0)W_+$,
the diagonal and cross contractions are
\begin{equation}
\begin{aligned}
W_+^\dagger W_+
&=\left(M^2+\frac{t_2^2q^2}{2}\right)\sigma_0,\\
W_+^\dagger(\rho_y\otimes\sigma_0)W_+
&=-M^2\sigma_z-Mt_2(q_y\sigma_x-q_x\sigma_y).
\end{aligned}
\label{eq:kp-contractions}
\end{equation}
In the cross contraction the scalar $q_xq_y$ terms cancel. The exchange
product $\sigma_x\sigma_y=\ii\sigma_z$ gives the out-of-plane term, and the products of
one exchange and one momentum vertex give the in-plane term.
Adding the direct and virtual contributions in the retained basis
$(P_+\uparrow,P_+\downarrow)$ gives
\begin{equation}
h_{\rm eff}^{(+)}(\bm q)
=\left[E_+^{(0)}+B_+ q^2\right]\sigma_0
+\alpha_+(q_y\sigma_x-q_x\sigma_y)+c_+\sigma_z
\label{Eq30}
\end{equation}
through total second order, with
\begin{align}
 E_+^{(0)}&=\epsilon_++\frac{\Lambda_+ M^2}{D_+},
 B_+=-\frac{t_2}{4}+\frac{\Lambda_+ t_2^2}{2D_+},\\
 \alpha_+&=-\frac{2 t_1t_2M\mathrm{sin\phi}}{D_+},
 c_+=-\frac{2 t_1 M^2\mathrm{sin\phi}}{D_+}.
 \label{eq:spincoeff}
\end{align}
For $|\phi|\ll1$, $\kappa=t_1\phi+O(\phi^3)$ and
$\mathcal D_+=4(t_1+t_2)^2+O(\phi^2)$. So, the Rashba and Zeeman coefficients are relative to 
$\alpha_+\simeq-M\phi$ and $c_+\simeq-M^2\phi $. The two spin-dependent terms vanish at $\phi=0$, where the $P_+$ doublet remains separated from the other orbital branches.

The effective spin field in the retained orbital is
$\bm d_+(\bm q)=(\alpha_+ q_y,-\alpha_+ q_x,c_+)$.
The two eigenvalues of Eq.~\eqref{Eq30} are
\begin{equation}
    E_{+}(\bm q)=E_+^{(0)}+B_+q^2
\pm\sqrt{\alpha_+^2q^2+c_+^2},
\end{equation}
Because the retained orbital basis is independent of spin, the leading
physical spin polarizations are
$\langle\bm\sigma\rangle_{+,\pm}
\simeq\pm\frac{\bm d_+(\bm q)}{|\bm d_+(\bm q)|}$. The in-plane component is tangential to circles about $\Gamma$ and odd in $\bm q$, whereas the out-of-plane component is even.

\section{III. Finite Berry curvature and orbital magnetic moment induced by LCO}
In this part, we study the finite Berry curvature and orbital magnetic moment that induced by LCO. Let $H_0\ket{u_{n\bk}}=E_{n\bk}\ket{u_{n\bk}}$, with bands ordered by
increasing energy, and define
$D^i_{nm}(\bk)=\bra{u_{n\bk}}\partial_{k_i}H_0\ket{u_{m\bk}}$.
For the Berry connection
$\mathcal A_{n,i}=\ii\langle u_{n\bk}|\partial_{k_i}u_{n\bk}\rangle$, the
out-of-plane Berry curvature is
\begin{equation}
\begin{aligned}
\Omega_{n,z}(\bk)
&=\partial_{k_x}\mathcal A_{n,y}-\partial_{k_y}\mathcal A_{n,x}\\
&=-2\operatorname{Im}\sum_{r\ne n}
\frac{D^x_{nm}(\bk)D^y_{mn}(\bk)}{(E_{n\bk}-E_{m\bk})^2}.
\end{aligned}
\label{eq:band-berry-curvature}
\end{equation}

\begin{figure}[t]
	\centering
	\includegraphics[width=1.\textwidth]{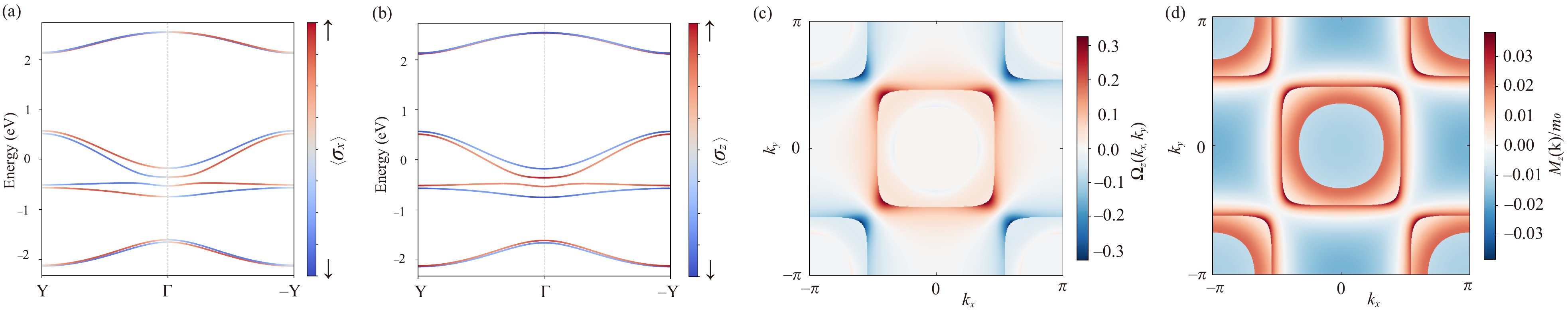}
	\caption{LCO-induced spin polarization and orbital responses of the
single-particle reference Hamiltonian $H_0(\phi,\bk)$ at $t_1=1\,\mathrm{eV}$,
$M/t_1=0.4$, $t_2/t_1=0.5$, $\phi=\phi_{HF}=0.1$.
(a),(b) single-particle band structure,
colored by the spin projections $\langle\sigma_x\rangle$ and
$\langle\sigma_z\rangle$, respectively.
(c) Berry curvature summed over occupied states,
$\Omega_z^{\rm occ}(\bk;0)=\sum_{E_{n\bk}<0}\Omega_{n,z}(\bk)$.
(d) Momentum-resolved orbital magnetization integrand
$\mathcal M_z(\bk;0)$, including both the occupied wavepacket moments
and the Berry-curvature correction in Eq.~\eqref{eq:occupied-geometric-response}.}
	\label{fig2_1.1}
\end{figure}

The wavepacket orbital magnetic moment, with
$e>0$ the elementary charge, is
\begin{equation}
\begin{aligned}
m_{n,z}(\bk)
&=\frac{e\ell^2}{\hbar}\operatorname{Im}
\bra{\partial_{k_x}u_{n\bk}}
(H_0-E_{n\bk})\ket{\partial_{k_y}u_{n\bk}}\\
&=-\frac{e\ell^2}{\hbar}\operatorname{Im}\sum_{r\ne n}
\frac{D^x_{nm}(\bk)D^y_{mn}(\bk)}{E_{n\bk}-E_{m\bk}}.
\end{aligned}
\label{eq:band-orbital-moment}
\end{equation}
where we use dimensionless momenta $k_i=\ell K_i$, where $\bm K$ is the physical
wave vector and $\ell$ is the Bravais lattice constant. The moment unit used below is
$m_0=e t_1\ell^2/\hbar$.
At zero temperature, $f_{n\bk}=\Theta(\mu-E_{n\bk})$. The occupied-state
curvature and the momentum-resolved orbital magnetization integrand are~\SMcite{ceresoli2006orbital,thonhauser2011theory,xiao2010berry}
\begin{equation}
\begin{aligned}
\Omega_z^{\rm occ}(\bk;\mu)&=\sum_n f_{n\bk}\Omega_{n,z}(\bk),\\
\mathcal M_z(\bk;\mu)&=\sum_n f_{n\bk}
\left[m_{n,z}(\bk)+\frac{e\ell^2}{\hbar}
(\mu-E_{n\bk})\Omega_{n,z}(\bk)\right].
\end{aligned}
\label{eq:occupied-geometric-response}
\end{equation}
The second term in $\mathcal M_z$ is the Berry-curvature correction to
the occupied wavepacket moments. The orbital moment per primitive cell
and the two-dimensional orbital magnetization density are
\begin{equation}
\mathfrak m_z^{\rm cell}(\mu)
=\int_{\rm BZ}\frac{d^2k}{(2\pi)^2}\mathcal M_z(\bk;\mu),
\label{eq:orbital-magnetization-integral}
\end{equation}
Thus $\mathfrak m_z^{\rm cell}$ has magnetic-moment units, and
$M_z^{\rm 2D}=\mathfrak m_z^{\rm cell}/\ell^2$ has units of moment per area. The surviving spin-space symmetry
$\mathcal B'=[C_{2\perp}\Vert C_{2z}]$ is represented, up to an overall
phase, by $U_{\mathcal B'}=R_{2z}\otimes\sigma_z$, where $R_{2z}$ exchanges
$A\leftrightarrow D$ and $B\leftrightarrow C$. It satisfies
\begin{equation}
U_{\mathcal B'}H_0(\phi,\bk)U_{\mathcal B'}^\dagger
=H_0(\phi,-\bk).
\label{eq:orbital-c2-symmetry}
\end{equation}
The spatial rotation preserves the $z$ component of an axial vector,
giving
\begin{equation}
\Omega_{n,z}(-\bk)=\Omega_{n,z}(\bk),\qquad
m_{n,z}(-\bk)=m_{n,z}(\bk).
\label{eq:orbital-even-parity}
\end{equation}
The same symmetry gives odd in-plane and even out-of-plane spin
polarization, as illustrated in Figs.~\ref{fig2_1.1}(a) and
\ref{fig2_1.1}(b). The effective time-reversal operation
$\mathcal A=(\mathbb I_4\otimes\sigma_x)\mathcal K$, with $\mathcal K$
complex conjugation, instead obeys
\begin{equation}
\mathcal A H_0(\phi,\bk)\mathcal A^{-1}=H_0(-\phi,-\bk).
\label{eq:orbital-phase-reversal}
\end{equation}
At $\phi=0$, $\mathcal A$ together with $\mathcal B'$ enforces vanishing traces of the Berry curvature and orbital moment within each degenerate doublet. A finite LCO phase breaks $\mathcal A$ and allows finite momentum-even orbital responses without SOC. Reversing $\phi$ reverses both responses at the same momentum, by combining Eqs.~\eqref{eq:orbital-even-parity} and \eqref{eq:orbital-phase-reversal}.

The numerical results in Fig.~\ref{fig2_1.1} (c) and (d) use $t_1=1\,\mathrm{eV}$, $M/t_1=0.4$, $t_2/t_1=0.5$, and $\phi=0.1\,\mathrm{rad}$ at zero temperature. The chemical potential is
fixed at $\mu=0\,\mathrm{eV}$ relative to the energy zero, so all states with $E_{n\bk}<0$ enter the occupied-state sums. A $640\times640$ momentum grid gives contributions of approximately $-9.1428\times10^{-3}\mu_B$ from the occupied wavepacket moments and $+8.9826\times10^{-3}\mu_B$ from the Berry correction, yielding $m_z^{\mathrm{cell}}\approx -1.60\times10^{-4} \mu_B$.

\section{IV. The comparability between superconductivity, coplanar exchange fields and LCO}
In this section, we investigate the superconductivity coexists with coplanar magnetic order and loop-current.  To describe the superconducting state, we introduce an attractive on-site interaction $-U$ ($U>0$) that mediates an $s$-wave pairing. The total lattice Hamiltonian is
\begin{equation}\label{eq:interaction}
H=H_{0}-U_{\rm lat}\sum_{R,\alpha}
c_{R\alpha\uparrow}^{\dagger}c_{R\alpha\downarrow}^{\dagger}
c_{R\alpha\downarrow}c_{R\alpha\uparrow}
\end{equation}
where $\alpha=A, B, C, D$ present the sites degree of freedom. Within the mean-field approximation, the uniform superconducting order parameter
is defined as  $\Delta_{\alpha}=-U_{\rm lat}\langle c_{R\alpha\downarrow} c_{R\alpha\uparrow}\rangle=-\frac{U_{\rm lat}}{N_c}
\sum_{\mathbf k}
c_{-\mathbf k\alpha\downarrow}
c_{\mathbf k\alpha\uparrow}$ and introducing the area-normalized
coupling $U\equiv a_0U_{\rm lat}$ with $a_0=A_c/4$ where $N_c$ is the number of primitive cells and $A_c$ is the primitive-cell area. The corresponding BdG Hamiltonian in momentum space reads
\begin{equation} \label{BdG}
\mathcal{H}^{\text {surf }}_{\mathrm{BdG}}(\mathbf{k})=\left(\begin{array}{cc}
H_0(\phi,\bm k)-\mu & D\otimes(i s_y) \\
-D^\dagger\otimes(i s_y) & -H_0^*(\phi,-\bm k)+\mu
\end{array}\right)
\end{equation}
Here we consider the general pairing matrix $D=\mathrm{diag}(\Delta_A,\Delta_B,\Delta_C,\Delta_D)$. 

For simplicity, we first consider the uniform pairing $\Delta_A=\Delta_B=\Delta_C=\Delta_D=\Delta$, so the mean-field free energy density in the fixed chemical potential reads
\begin{equation}\label{free}
\mathcal F(T, \Delta)=\frac{|\Delta|^2}{U}
-\frac{1}{2\beta A}\sum_{\bk,\nu}
\ln\!\left(1+e^{-\beta E_{\bk,\nu}}\right).
\end{equation}
where $\beta=\frac{1}{k_BT}$, $A=N_cA_c$ is the sample area and $E_{\bk,\nu}$ are the eigenvalues from the Eq.~\ref{BdG}. The critical temperature $T_c$ is obtained by numerically solving the linearized gap equation $\partial^2 \mathcal{F}(T, \Delta) /\left.\partial \Delta^2\right|_{\Delta=0}=0$. In the absent coplanar magnetic order $M$ and the phase of loop-current $\phi$, the critical temperature of the superconductor is $T_0$. 


Second, we examine the different energies of vortex and non-vortex case for the pairing. 
In this case, we use the different phase factors of pairing with the basis order $A,B,C,D$, say $\Delta_\alpha^{(p)}=\Delta e^{i\theta_{\alpha}^{(p)}}$, where $p=0$ or $\pm$ describe the chiralities of vortex. Thus, the three vectors with and without vortex are
\begin{equation}\label{eq:patterns}
\Delta^{(0)}=\Delta(1,1,1,1),\qquad
\Delta^{(+)}=\Delta(1,\ii,-\ii,-1),\qquad
\Delta^{(-)}=\Delta(1,-\ii,\ii,-1).
\end{equation}

Define the discrete phase winding on this oriented path by
\begin{equation}
w_p=\frac{1}{2\pi}\sum_{(\alpha,\beta)\in\mathcal C}
\operatorname{Arg}\!\left[e^{\ii(\theta_\beta^{(p)}-\theta_\alpha^{(p)})}\right],
\quad
\mathcal C=\{(A,B),(B,D),(D,C),(C,A)\},
\end{equation}
where $\operatorname{Arg}$ takes its principal value in $(-\pi,\pi]$.
Then $w_0=0$ and $w_\pm=\pm1$. With the coordinates specified above,
$\mathcal C$ runs clockwise; the labels $+$ and $-$ refer to this path,
not to a counterclockwise continuum vorticity convention.
Every small square carries the same assigned pattern.

In the zero-temperature limit, the above free energy Eq.~\ref{free} can be simplied as
\begin{equation}\label{eq:T0}
\mathcal F_p(0, \Delta)=\frac{|\Delta|^2}{U}
+\frac{1}{2A}\sum_{\bk,\nu}
E_{\bk\nu}^{(p)}\Theta(-E_{\bk\nu}^{(p)}).
\end{equation}
Here we take the $\lim_{\beta\to\infty}-\frac{1}{\beta}\ln(1+e^{-\beta E})
=E\Theta(-E)=\min(E,0)$ and $\Theta$ is the step function. And $E^{(p)}_{\bk,\nu}$ are the eigenvalues from the BdG Hamiltonian Eq.~\ref{BdG} with the phase-dependent pairing. 
For equal amplitudes, the difference between a winding pattern and
the uniform pattern is
\begin{align}\label{eq:diff}
\delta\mathcal F_p&\equiv\mathcal F_p-\mathcal F_0,\\
\delta\mathcal F_p(0)&=
\frac{1}{2A}\sum_{\bk,\nu}\left[
E_{\bk\nu}^{(p)}\Theta(-E_{\bk\nu}^{(p)})
-E_{\bk\nu}^{(0)}\Theta(-E_{\bk\nu}^{(0)})\right].
\end{align}
A positive difference means that the uniform configuration is energetically favored over
the specified winding configuration at the same $\mu$ and $\Delta$. These free-energy differences yield the energetic comparison between the uniform and winding pairing configurations presented in the main text.

\begin{figure}[t]
	\centering
	\includegraphics[width=0.6\textwidth]{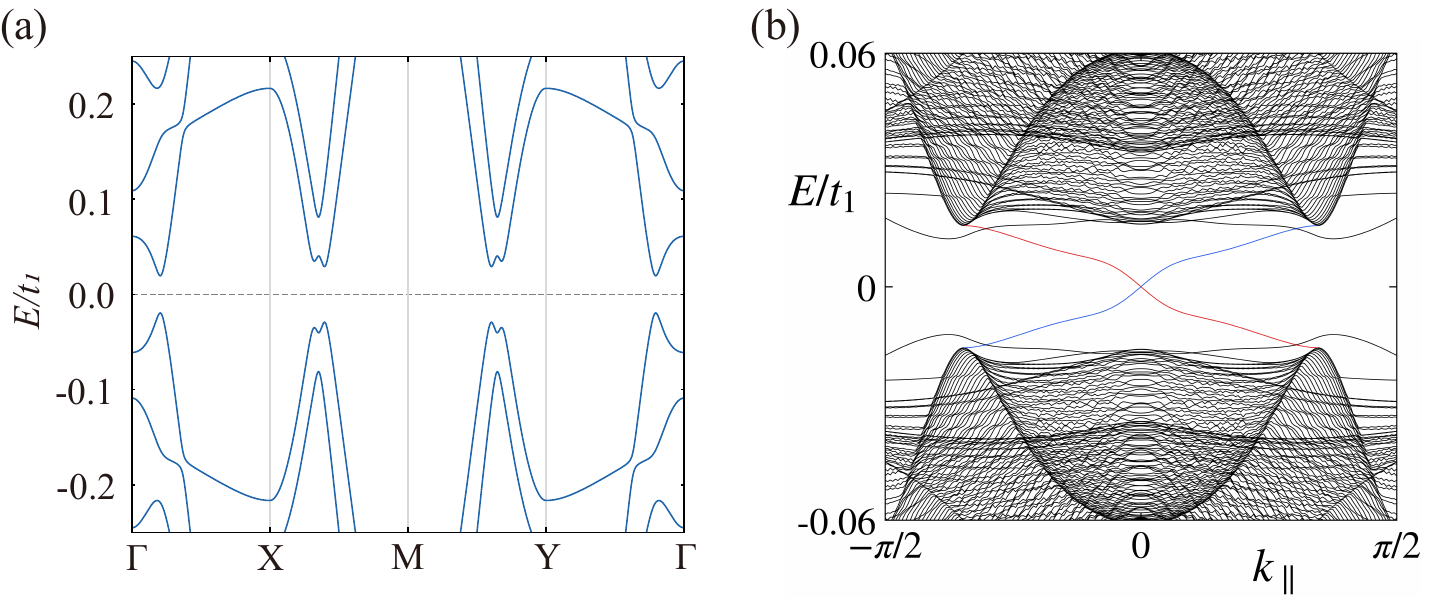}
	\caption{ (a) The band structure of BdG Hamiltonian Eq.~\ref{BdG} for the uniform $s$-wave pairing. (b) The edge states with open boundary conditions along (110) direction. The red (blue) solid line denotes a branch of chiral Majorana edge state on the right (left) boundary. Parameters: $\mu/t_1=0.3, M/t_1=0.4, t_2/t_1=0.5,\Delta/t_1=0.05, \phi = 0.1$.}
	\label{fig3_1.1}
\end{figure}

Fig.~\ref{fig3_1.1} (a) shows the bulk BdG
spectrum for the uniform $s$-wave pairing  throughout the Brillouin
zone, exhibiting a finite superconducting gap around zero energy.
With open boundary conditions along the $(110)$ direction,
Fig.~\ref{fig3_1.1} (b) reveals gapless chiral Majorana edge states traversing the bulk gap
and crossing zero energy near $k_{\parallel}=0$.
The red and blue branches are localized at the right and left
boundaries, respectively, and have opposite group velocities along
the strip. A single chiral Majorana channel therefore appears on each boundary,
providing an edge-state signature of the chiral topological
superconducting phase.

\begingroup
\makeatletter
\renewcommand{\rmdefault}{ptm}\rmfamily
\renewcommand{\@bibsetup}[1]{\setlength{\topsep}{0pt}\NATx@bibsetnum{#1}}
\begin{NAT@thebibliography}{3}
\spaceskip=0.25em plus 0.12em minus 0.1em
\bibitem{ceresoli2006orbital}
D.~Ceresoli, T.~Thonhauser, D.~Vanderbilt, and R.~Resta,
Orbital magnetization in crystalline solids: Multi-band insulators, Chern~insulators, and metals,
\href{https://doi.org/10.1103/PhysRevB.74.024408}{Phys. Rev. B \textbf{74}, 024408 (2006)}.

\bibitem{thonhauser2011theory}
T.~Thonhauser, Theory of orbital magnetization in solids,
\href{https://arxiv.org/abs/1105.5251}{Int. J. Mod. Phys. B \textbf{25}, 1429 (2011)}.

\bibitem{xiao2010berry}
D.~Xiao, M.-C.~Chang, and Q.~Niu, Berry phase effects on electronic properties,
\href{https://doi.org/10.1103/RevModPhys.82.1959}{Rev. Mod. Phys. \textbf{82}, 1959 (2010)}.
\end{NAT@thebibliography}
\makeatother
\endgroup
    
\end{document}